\documentclass[%
 reprint,onecolumn,
 aps,
]{revtex4-2}

\usepackage{lineno}
\usepackage{graphicx}
\usepackage{dcolumn}
\usepackage{bm}
\usepackage{xcolor}
\usepackage{physics}
\usepackage{tikz}
\definecolor{fgreen}{RGB}{204,223,181}
\definecolor{arm}{RGB}{100,140,171}
\usetikzlibrary{arrows.meta, fit, shapes, positioning}
\usetikzlibrary{arrows.meta, decorations.pathmorphing}
\usepackage{amsmath}
\usepackage{amssymb}
\usepackage{braket}

\begin{document}

\title{Maximal steered coherence  in the black hole quantum atmosphere}

\author{Johann Gil$^{1}$}
\author{Adam Z. Kaczmarek$^1$}\email{adamzenonkaczmarek@gmail.com}
\author{Dominik Szcz{\c{e}}{\'s}niak$^1$}

\affiliation{
$^1$Institute of Physics, Faculty of Science and Technology, Jan D{\l}ugosz University in Cz{\c{e}}stochowa, 13/15 Armii Krajowej Ave., 42200 Cz{\c{e}}stochowa, Poland
}
\date{\today}

\begin{abstract}

Quantum steering provides a way to remotely prepare quantum coherence in a distant subsystem by local measurements. However, the influence of spacetime geometry on this capability is yet to be fully understood. In this work, we investigate these aspects using maximal steered coherence (MSC). We consider a maximally entangled state of fermionic modes shared between two observers, Alice and Bob, one asymptotically far from the black hole and the other positioned at some distance from it. Within the quantum atmosphere argument, we model the spatially dependent influence of the black hole through the local Hartle-Hawking temperature and examine MSC across three subsystems: physically accessible (Alice-Bob), inaccessible (Alice-Anti-Bob), and the exterior-interior (Bob-Anti-Bob, in the Bob $\rightarrow$ Anti-Bob direction). Our results reveal characteristic radial variations of MSC associated with the quantum atmosphere, with the most visible changes occurring where the local temperature reaches its maximum. Since MSC depends on Bob's position only through the local temperature, remote coherence preparation becomes insensitive to Bob's placement far from that region. The results obtained here establish MSC as a viable operational resource for steering-based remote coherence preparation in curved spacetime.

\end{abstract}

\maketitle

\section{Introduction}

The second quantum revolution, driven by the controlled manipulation of quantum systems, promises major breakthroughs in science and technology \cite{deutsch2020, deparny2023}. Of particular importance is the fact that quantum state manipulation allows encoding information at the lowest possible physical level, an aspect constituting the foundation of the so-called quantum information science (QIS) \cite{deparny2023, deutsch2020}. In this context, phenomena such as superposition, nonlocality, entanglement, and the no-cloning of arbitrary unknown quantum states come into play. The technologies that exploit them can be classified into three different categories: computing (annealers, noisy processors), sensing (cold-atom accelerometers, optical clocks, magnetometers), and communication (quantum information networks (QINs), cryptography) \cite{deparny2023, deutsch2020}. The latter plays a pivotal role as the backbone of the entire information architecture, interconnecting distributed logical units and sensors. However, the related quantum resources are usually sensitive to the environment \cite{horodecki2009,dakic2012}. Their creation and manipulation are very demanding tasks, requiring not only the presence of a resource but also an extremely precise quantum control of it \cite{dakic2012}. The latter constraint motivates a shift from the static characterization of correlations toward their capacity to support specific protocols. An especially relevant protocol is remote state preparation. This protocol is a variant of quantum state teleportation in which the sender (Alice) knows the quantum state meant for the receiver (Bob). In this protocol, Alice performs a local measurement on an associated qubit, and the outcome conditionally prepares Bob's state \cite{bennett2001,dakic2012}. This ability of Alice to remotely prepare Bob's state is called quantum steering \cite{jones2007,uola2020}. Interestingly, quantum coherence can be induced by steering \cite{hu2016,lee2025}, avoiding the need to send quantum states directly through lossy channels that would otherwise diminish their coherence. This fact is particularly notable at long distances, addressing the problem of the quantum coherence robustness against related environmental noise \cite{bennett2001,dakic2012}.

Still, it is instructive to discuss remote coherence preparation with respect to the physical effects that may appear at remote locations. Recent studies show that special attention should be given to gravitational and relativistic effects, which underlie the relativistic quantum information (RQI) and communication domain \cite{alsing2004,alsing2006,fuentes2010,bruschi2013,hu2018,kohlrus2019}. These effects arise not only in the terrestrial regime \cite{kohlrus2017,liu2020} but also at interplanetary scales \cite{sidhu2021,villoresi2008}, where the aforementioned problems manifest to an extreme extent. In this context, a particularly convenient environment for our investigations is the vicinity of a black hole (BH), with its prominent quantum phenomenon of Hawking radiation \cite{navarro2005,ge2008,giddings2016}. Owing to its gravitational field, a black hole can amplify relativistic effects on nearby quantum probes, allowing their response to be tested with respect to the radial dependence, as in the quantum atmosphere argument \cite{giddings2016,hod2016,eune2019}. In this context, one can consider a specific setup involving a bipartite quantum system shared between two spatially separated quantum information nodes: Bob, hovering close to the event horizon, and Alice, remaining in the asymptotically flat region away from the black hole \footnote{In the language and  terminology of quantum communication: Alice
and Bob are two \emph{nodes} sharing a quantum \emph{link}, and the scaled radius $r/r_h$ is interpreted as the placement of the receiving node within the region affected by BH quantum atmosphere noise.}. Indeed, previous works have shown that signatures of the mentioned quantum atmosphere can be observed in the spectrum of some quantum measures \cite{kaczmarek2023b,kaczmarek2025,liu2026}. However, the remote preparation of coherence requires appropriate quantifiers, such as steering-induced coherence (SIC) \cite{hu2016}, coherence of assistance (COA) \cite{zhao2021}, assisted distillable coherence (ADC) \cite{chitambar2016}, and maximal steered coherence (MSC) \cite{hu2016b}. Among these, the last one appears to be particularly well-suited for the current study, as it captures quantum coherence that is remotely created by Alice in Bob's subsystem without requiring an externally chosen coherence basis \cite{hu2016b}. This property is essential in the following study since no preferred local basis is naturally defined in curved spacetime, and the notion of a local mode may itself depend on the observer's trajectory \cite{alsing2006}. Moreover, MSC is inherently one-sided, with Alice steering Bob, and therefore matches the physical asymmetry of the setup, in which only Bob is affected by the black hole \cite{hu2016b}. Accordingly, MSC is expected to reveal insightful radial signatures in the quantum atmosphere, showing how it redistributes the ability to steer between the accessible Alice-Bob and inaccessible Alice-Anti-Bob systems, which are expected to respond complementarily \cite{kaczmarek2025, liu2026}.
 
The paper is organized as follows: In Section II, we introduce the fermionic modes as a convenient case study for bipartite quantum systems in a relativistic setting \cite{he2016, hu2018, kaczmarek2023}. Next, we introduce the corresponding Dirac equation in Schwarzschild spacetime as well as the Kruskal-Bogoliubov framework \cite{wang2010, kaczmarek2023b, kaczmarek2025}. In Section III, we present the quantum communication setup between Alice and Bob, with the local Hartle-Hawking temperature \cite{eune2019, kaczmarek2023b}, which is employed to model the radial dependence of the Alice-Bob system. In what follows, we analyze the MSC measure within three bipartitions using this temperature: (i) the physically accessible bipartition of Alice-Bob, (ii) the inaccessible bipartition of Alice-Anti-Bob, and (iii) the bipartition of Bob-Anti-Bob, which involves modes from both sides of the event horizon (EH). In Section IV, we summarize the results and discuss their implications for remote coherence preparation and quantum-communication tasks under relativistic settings.

\section{Dirac fields in BH spacetime}

To study the behavior of maximal steered coherence near the quantum atmosphere, we begin with a fermionic initial state. We remark that fermionic modes are more resistant to Hawking radiation than bosonic ones and retain nonzero correlations even as the radiation temperature approaches infinity \cite{he2016, hu2018, kaczmarek2023}.

We consider the Dirac equation in curved spacetime \cite{lanzagorta2014}:
\begin{align}
    (i\gamma^a e^\mu_aD_\mu-m)\psi=0,
    \label{eq:1}
\end{align}
where $D_\mu=\partial_\mu-\frac{i}{4}\omega^{ab}_\mu \sigma_{a b}$, $\sigma_{ab}=\frac{i}{2}\left[\gamma_a,\gamma_b\right]$, $e^\mu_a$ is the vierbein and $\omega^{ab}_\mu$ denotes the spin connection.

Following Giddings' argument \cite{giddings2016}, we consider the dimensionally reduced line element for a Schwarzschild black hole:
\begin{align}
ds^2=-f(r)dt^2 + f(r)^{-1}dr^2,
\label{eq:2}
\end{align}
with $f(r)=1-r_{h}/r$, where $r$ and $r_{h}$ denote the radial coordinate and the radius of the event horizon, respectively. We substitute this metric into the Dirac equation given in Eq.~\eqref{eq:1}. 

The solutions of this Dirac equation for regions $I$ (outside the EH) and $II$ (inside the EH) are:
\begin{align}
    \psi_{\textbf{k},s}^{I+}=\vartheta_s e^{-i\omega u}, \;\;\; \psi_{\textbf{k},s}^{II+}=\vartheta_s e^{i\omega u},
     \label{eq:3}
\end{align}
where $\omega$ is the frequency of the Dirac field, $\textbf{k}$ is the wave vector labeling the modes, and $\vartheta_s$ denotes the Dirac spinor associated with the spin index $s$ \cite{kaczmarek2023}. The plane-wave form of Eq.~\eqref{eq:3} corresponds to the outgoing modes of the dimensionally reduced $(t,r)$ geometry of Eq.~\eqref{eq:2} in the near-horizon regime, where the radial Dirac equation can be split into outgoing and ingoing sectors \cite{giddings2016,kaczmarek2023}. For more details behind this approach, we refer to \cite{damour1976,navarro2005}. Additionally, $u=t-r_*$ and $v=t+r_*$ denote the outgoing and ingoing Eddington-Finkelstein null coordinates, respectively \cite{navarro2005}. Here, $r_*=r+2GM\ln|r/(2GM)-1|$ is the Schwarzschild tortoise coordinate, and $M$ is the black hole mass. Throughout this work, we adopt natural units $G=c=\hbar=k_B=1$ \cite{du2024}.  

Using the solutions of Eq.~\eqref{eq:3} as basis functions, the Dirac field can be expanded as:
\begin{align}
    \psi_{out} = \sum_{s} \int d\textbf{k} \left[ a_{\textbf{k},s}^I \psi_{\textbf{k},s}^{I+} + a_{\textbf{k},s}^{II} \psi_{\textbf{k},s}^{II+} + b_{\textbf{k},s}^{\dagger I} \psi_{\textbf{k},s}^{I-} + b_{\textbf{k},s}^{\dagger II} \psi_{\textbf{k},s}^{II-} \right],
 \label{eq:4}
\end{align}
where $a^I_{\textbf{k},s}$ ($a^{II}_{\textbf{k},s}$) and $b^{\dagger I}_{\textbf{k},s}$ ($b^{\dagger II}_{\textbf{k},s}$) are the fermionic annihilation and antifermion creation operators for the exterior (interior) of the black hole, respectively. These operators satisfy the anticommutation relations:
\begin{align}
    \{a^I_{\textbf{k},s}, a^{I\dagger}_{\textbf{k'},s'}\} = \delta(\textbf{k}-\textbf{k}')\delta_{\textbf{ss'}}, \;\;\; \{a^I_{\textbf{k},s}, a^{I}_{\textbf{k}',s'}\} = 0.
    \label{eq:5}
\end{align}
Analogous relations hold for the interior-mode operator $a^{II}$ and for the antiparticle operators ($b^{I}$, $b^{II}$).
To obtain a complete basis for the analytic modes with positive energy, we use Kruskal coordinates and the Damour-Ruffini method \cite{damour1976, dey2017}.

\noindent Introducing the light-like Kruskal coordinates \cite{damour1976,dey2017,kaczmarek2023}:
\begin{align}\nonumber
U=-\frac{1}{\kappa}e^{-\kappa u},
\quad V=\frac{1}{\kappa}e^{\kappa v},
\quad (r>r_h),
\\
U=\frac{1}{\kappa}e^{-\kappa u},
\quad V=\frac{1}{\kappa}e^{\kappa v},
\quad (r<r_h),
\label{eq:6}
\end{align}
where $\kappa=\frac{1}{4 G M}$ is the surface gravity \cite{navarro2005}, we can rewrite the solutions of Eq.~\eqref{eq:3} as:
\begin{align}
\psi_{k,s}^{I+}=\vartheta_s(-U\kappa)^{{i\omega/\kappa}},
\qquad
\psi_{k,s}^{II+}=\vartheta_s(U\kappa)^{-{i\omega/\kappa}}.
     \label{eq:7}
\end{align}

\noindent Next, by performing an analytical continuation, we construct a complete basis for all positive-frequency modes:
\begin{align}
    \zeta^{I+}_{\textbf{k},s}=e^{\pi \omega/( 2\kappa)}\psi_{\textbf{k},s}^{I+}+e^{-\pi \omega /(2 \kappa)}{\psi}_{\textbf{k},s}^{II-}, \;\;\;\;
   \nonumber \zeta^{II+}_{\textbf{k},s}=e^{-\pi \omega/( 2\kappa)}{\psi}_{\textbf{k},s}^{I-}+e^{\pi \omega/(2\kappa)}{\psi}_{\textbf{k},s}^{II+}.
\end{align}

\noindent Finally, the Dirac fields expanded in the appropriate Kruskal basis are:
\begin{align}
    \Psi=\sum_s \int d\textbf{k}\frac{1}{\sqrt{2\cosh(\pi \omega/\kappa)}}\Big[ c^I_{\textbf{k},s}\zeta^{I+}_{\textbf{k},s}+c^{II}_{\textbf{k},s}\zeta^{II+}_{\textbf{k},s} +d^{I\dagger}_{\textbf{k},s}\zeta^{I_-}_{\textbf{k},s}+d^{II\dagger}_{\textbf{k},s}\zeta^{II_-}_{\textbf{k},s}\Big],
    \label{eq:8}
\end{align}
where $c^I_{\textbf{k},s}$, $c^{II}_{\textbf{k},s}$, $d_{\textbf{k},s}^{I\dagger}$, and $d_{\textbf{k},s}^{II\dagger}$ are the annihilation and creation operators associated with the Kruskal vacuum in regions $I$ and $II$ \cite{pan2008}.

Using the Bogoliubov transformation, we establish the relation between operators in the black hole and Kruskal spacetimes \cite{ge2008}. The Kruskal vacuum and excited states correspond to two-mode squeezed states of the black hole in the following manner \cite{navarro2005,kaczmarek2023}:
\begin{align}  
    \nonumber &\ket{0_{\textbf{k}}}^+=\alpha\ket{0_\textbf{k}}_I^+\ket{0_{-\textbf{k}}}^-_{II}+\beta \ket{1_\textbf{k}}_I^+\ket{1_{-\textbf{k}}}^-_{II},\\&\ket{1_{\textbf{k}}}^+=\ket{1}^+_{I}\ket{0_{-\textbf{k}}}_{II}^-,
    \label{eq:9}
\end{align}
with the Bogoliubov coefficients \cite{lanzagorta2014}:
\begin{align}
    \alpha=\frac{1}{\sqrt{e^{-\omega /T_{}}+1}},\;\;\; \beta=\frac{1}{\sqrt{e^{\omega /T_{}}+1}},
     \label{eq:10}
\end{align}
where $T$ denotes the temperature of the emitted radiation. Within our framework, we adopt the effective description in which the dependence of the Bogoliubov coefficients is parametrized by the local temperature $T_{HH}(r)$, associated with the quantum atmosphere argument \cite{eune2019}. It is important to add that in the standard derivation the coefficients in Eq.~\eqref{eq:10} are evaluated at the Hawking temperature $T_H$, so that replacing $T_H$ by the local temperature $T_{HH}(r)$ is an effective  assumption of the quantum-atmosphere picture rather than a consequence of the Bogoliubov transformations. Accordingly, a vanishing effective temperature should be regarded as vanishing effective noise in this model, not as the absence of all excitations of the detector. The $\ket{n}_I$ and $\ket{n}_{II}$ are associated with the orthogonal bases for the regions outside and inside of the black hole \cite{navarro2005,alsing2006}. We remark that the Bogoliubov coefficients are spin-independent and diagonal, since the analytical continuation of the Damour-Ruffini method acts on the mode phase rather than on the spinor $\vartheta_s$. Thus, we fix one polarization and drop the index $s$ in our considerations \cite{damour1976}. 

Additionally, we note that the creation and annihilation operators for the BH and the Kruskal frames are related via \cite{navarro2005,de2012}:
\begin{align}
    c^I_\textbf{k}=\alpha a^I_\textbf{k} -\beta b^{II\dagger}_\textbf{k}.
\label{eq:11}
\end{align}

\section{The maximal steered coherence}

In order to investigate maximal steered coherence, we consider a maximally entangled fermionic state in the asymptotically flat region of the Schwarzschild black hole:
\begin{align}
    |\Phi\rangle_{AB}=\frac{1}{\sqrt{2}}(|0\rangle_A|1\rangle_B - |1\rangle_A|0\rangle_B),
    \label{eq:12}
\end{align}
where modes $A$ and $B$ are associated with Alice and Bob, respectively. Alice remains stationary in the asymptotically flat region, while Bob hovers at a distance $r$ from the black hole center, where $r > r_h$.

According to Giddings' quantum atmosphere argument \cite{giddings2016}, the radiation originating from that region causes the modes perceived by observers near the EH to transform into the Kruskal ones via the Bogoliubov transformation \cite{ge2008, pan2008}. Hence, by using Eqs.~\eqref{eq:9} and~\eqref{eq:10}, we can rewrite Eq.~\eqref{eq:12} as:
\begin{align}
       |\Phi\rangle_{AB\bar{B}}=\frac{1}{\sqrt{2}}(\ket{0}_A\ket{1}_B\ket{0}_{\bar{B}}-\alpha\ket{1}_A\ket{0}_B\ket{0}_{\bar{B}}-\beta\ket{1}_A\ket{1}_B\ket{1}_{\bar{B}}),
    \label{eq:13}
\end{align}
where mode $\bar{B}$ is associated with Anti-Bob. From now on, we use the notation $AB$ to indicate the steering direction $A\rightarrow B$, and similarly for the other bipartitions.

For our system, after tracing over the modes inside the event horizon, we obtain the density matrix of the Alice-Bob system:
\begin{align}
\rho_{AB}=\frac{1}{2}
\begin{pmatrix}
0 & 0 & 0 & 0\\
0 & 1 & -\alpha & 0\\
0 & -\alpha & \alpha^2 & 0\\
0 & 0 & 0 & \beta^2
\end{pmatrix},
\label{eq:14}
\end{align}
where $\alpha$ and $\beta$ are the Bogoliubov coefficients defined in Eq.~\eqref{eq:10}.

Similarly, tracing over $B$ and $A$ yields the density matrix of the Alice-Anti-Bob system:
    \begin{align}
\rho_{A\bar{B}}=
                       \begin{pmatrix}
                         \frac{1}{2} & 0 & 0 & -\frac{\beta}{2} \\
                         0 & 0 & 0 &0 \\
                         0 & 0 & \frac{\alpha^2}{2} & 0 \\
                         -\frac{\beta}{2} & 0 & 0 & \frac{\beta^2}{2} \\
                       \end{pmatrix},
\label{eq:15}
\end{align}
and Bob-Anti-Bob:
\begin{align}
\rho_{B\bar{B}}=\frac{1}{2}
                       \begin{pmatrix}
                         \alpha^2 & 0 & 0 & \alpha\beta \\
                         0 & 0 & 0 & 0 \\
                         0 & 0 & 1 & 0 \\
                         \alpha\beta & 0 & 0 & \beta^2 \\
                       \end{pmatrix},
\label{eq:16}
\end{align}
respectively.

Maximal steered coherence (MSC) quantifies the maximum coherence that Alice can remotely generate in Bob's subsystem through local measurements. For a two-qubit state $\rho_{AB}$, it is defined as \cite{hu2016b,du2024,li2024}:
\begin{align}
C(\rho_{AB}) = \inf_{\{|\xi_i\rangle\}} \left\{ \max_{M \in \text{POVM}} C_{l_1}^{\{|\xi_i\rangle\}}(\rho_{B|M}) \right\},
\label{eq:17}
\end{align}
where $M$ is a positive operator-valued measure (POVM) element describing Alice's measurement on her qubit, and $\rho_{B|M} = \operatorname{tr}_A[(M \otimes \mathbb{I})\rho_{AB}]/p_M$ is Bob's resulting post-measurement state, obtained with probability $p_M = \operatorname{tr}[(M \otimes \mathbb{I})\rho_{AB}]$. The quantity $C_{l_1}^{\{|\xi_i\rangle\}}(\rho_{B|M})$ denotes the $l_1$-norm coherence of $\rho_{B|M}$ with respect to the reference basis $\{|\xi_i\rangle\}$, which is the eigenbasis of Bob's reduced state $\rho_B=\operatorname{tr}_A(\rho_{AB})$. In this manner, MSC may be regarded as the maximal quantum coherence that can be created in Bob’s local quantum system through local measurements of Alice \cite{hu2016b,du2024}.

Next, to obtain the MSC for the state given by Eq.~\eqref{eq:14}, one needs to perform the maximization over the set of projective measurements $M=(1+\textbf{m} \cdot \sigma)/2$, with $\sigma$ being Pauli matrices and $\textbf{m}=(\sin(\theta)\cos(\phi), \sin(\theta)\sin(\phi), \cos(\theta))$ for polar ($\theta$) and azimuth ($\phi$) angles \cite{du2024}. Then, the obtained post-measurement state for the qubit $B$ is:
\begin{align}
\rho_{B|M}=\frac{1}{2}
\begin{pmatrix}
\alpha^2(1-\cos\theta) &
-\alpha e^{-i\phi}\sin\theta\\
-\alpha e^{i\phi}\sin\theta &
1+\beta^2+\alpha^2\cos\theta
\end{pmatrix},
\label{eq:18}
\end{align}
with $p_M=\operatorname{tr}[(M\otimes\mathbb{I})\rho_{AB}]=1/2$, independent of $\theta$ and $\phi$, since $\rho_A=\mathbb{I}/2$ \cite{du2024}.

Thus, one can arrive at the MSC for the state $AB$:
\begin{align}
C(\rho_{AB}) = \frac{1}{\sqrt{1 + e^{-\omega/T}}},
\label{eq:19}
\end{align}
where $T$ is the temperature experienced by Bob. 
In a similar manner, one can obtain MSC between Alice and Anti-Bob in the form:
\begin{align}
C(\rho_{A\bar{B}}) = \frac{1}{\sqrt{1 + e^{\omega/T}}}.
\label{eq:20}
\end{align}
Moreover, the MSC between Bob and Anti-Bob ($B\rightarrow\bar{B}$ direction) is given by:
\begin{align}
    C(\rho_{B\bar{B}})=\frac{1}{\sqrt{2+e^{\omega/T}}}. 
\label{eq:21}
\end{align}
MSC is directional: for the reverse direction ($\bar{B}\rightarrow B$) one finds $C=\alpha\beta/\sqrt{1-\alpha^{4}}=1/\sqrt{2+e^{-\omega/T}}$, which decreases with temperature and is not analyzed here. Since $\bar{B}$ lies behind the event horizon, $C(\rho_{B\bar{B}})$ is a property of the state and does not strictly imply that any measurement outcome can be communicated between Bob and his counterpart behind the horizon.

Since our goal is to characterize the influence of the quantum atmosphere on this resource quantifier, we use the Hartle-Hawking temperature ($T=T_{HH}(r)$) as the local temperature \cite{eune2019,kaczmarek2023b}:
\begin{align}
    T_{HH}(r)=T_H \sqrt{1-\frac{r_h}{r}}\sqrt{1+2\frac{r_h}{r}+\big(\frac{r_h}{r}\big)^2\Big(9+4D_{HH}+36 \ln(\frac{r_h}{r})\Big)},
    \label{eq:22}
\end{align}
with $T_H=\frac{1}{4\pi r_h}$ and $D_{HH}$ denoting the undetermined constant of the stress tensor for the Hartle-Hawking vacuum. Following Ref.~\cite{eune2019}, we restrict our analysis to $D_{HH}\geq 23.03$. It is important to remark that the temperature given by Eq.~\eqref{eq:22} vanishes at the horizon ($r = r_h$) and approaches the Hawking temperature at spatial infinity ($r\rightarrow\infty$). Additionally, it reaches its peak at some macroscopic radial distance from the event horizon, corresponding to the characteristic region of the quantum atmosphere \cite{eune2019}. The expression in Eq.~\eqref{eq:22} is crucial to our analysis as it allows us to examine the sensitivity of MSC to local temperature variations as the radial distance from the black hole varies. This enables us to study the signatures of the quantum atmosphere in MSC measures \cite{kaczmarek2023b}. 

With the aim of studying how the maximal steered coherence behaves under the assumption of the quantum atmosphere argument, we consider how the MSC changes with the scaled distance $r/r_h$ of Bob from the black hole. In such a manner, one can identify the way in which MSC is distributed across various distances from the event horizon, probing the behavior of the remote coherence preparation for different radial placements of the receiving node.

\begin{figure}[htbp]
  \centering
  \begin{tikzpicture}[>=latex,
    box/.style={draw, rounded corners=3pt, minimum width=2.0cm,
                minimum height=1.1cm, align=center}]
    \node[box, fill=red!8] (A) at (0,0) {Alice};
    \node[draw, circle, fill=white, minimum size=0.9cm] (M) at (0,-1.9) {$M$};
    \draw[->] (A) -- (M);
    \node[box, fill=orange!10] (B) at (6,0) {Bob};
    \node[box, fill=green!15] (E) at (6,-3.2) {$\bar B$};
    \draw[thick, decorate, decoration={coil, aspect=0, segment length=4pt,
          amplitude=1.5pt}] (A.east) -- node[above]{$\Phi_{AB}$} (B.west);
    \draw[->, black, thick, dashed] (M.east) to[bend left=18]
          node[above, sloped]{local measurement} (B.south west);
    \node[black, align=center] at (3.1,-2.3)
         {steers coherence into $B$\\[1pt]{$C(\rho_{AB})$}};
    \draw[->, gray] (B.south) -- node[right]{$\mathcal E^c$} (E.north);
    \node[gray, align=center] at (7.6,-1.6)
         {complementary\\channel\\$C(\rho_{A\bar B})$};
  \end{tikzpicture}
  \caption{Steering-based remote coherence preparation: Alice's local measurement generates coherence in Bob's subsystem, while the complementary resource is carried by the physically inaccessible mode $\bar B$ behind the event horizon.}
  \label{fig:1}
\end{figure}
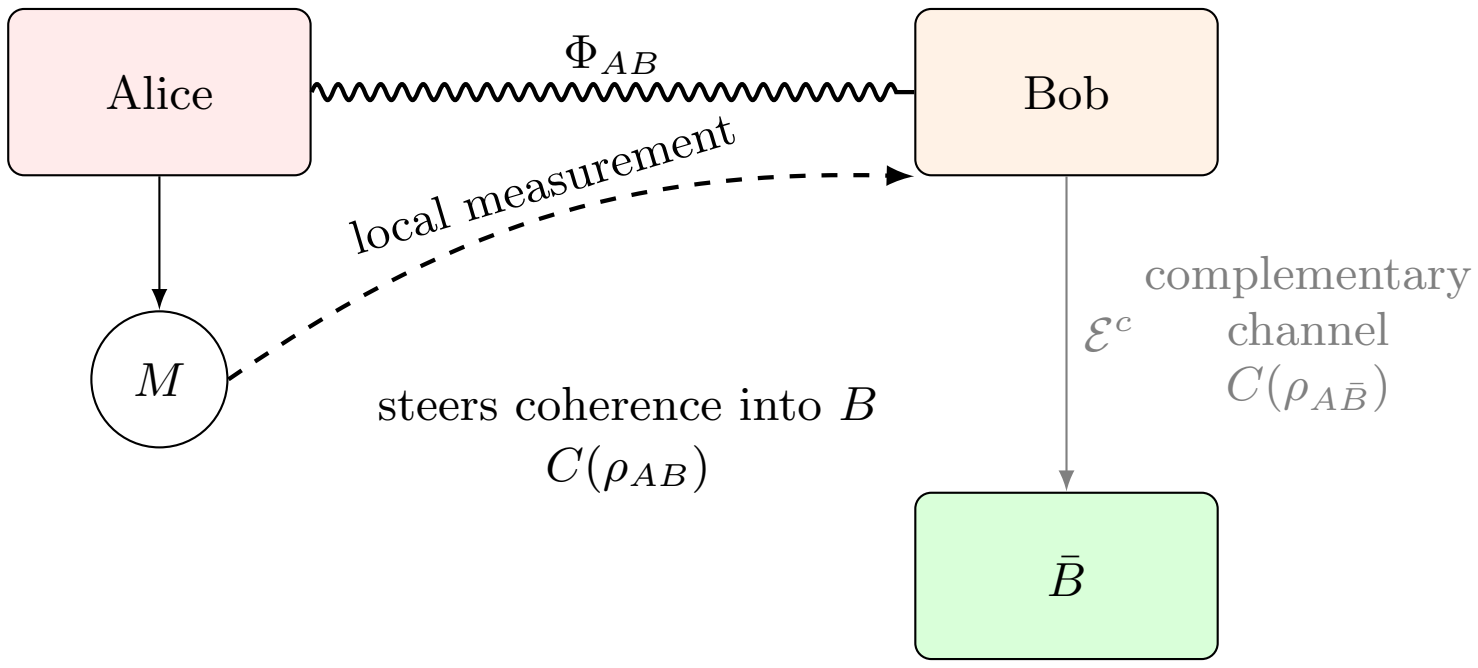

We note that, from an operational perspective, $A$ and $B$ represent two nodes of a quantum link sharing the initial state given by Eq.~\eqref{eq:12} \cite{alsing2006,bradler2012,bruschi2013}. In this picture, the radial placement of subsystem $B$ determines the local thermal noise experienced by Bob's detector, with the temperature $T_{HH}(r)$ from Eq.~\eqref{eq:22} playing the role of an effective, spatially structured strength of the noise analogous to the thermal-noise channels \cite{rosati2018}. The inaccessible mode $\bar{B}$, located behind the event horizon, plays the role of the environment in the Stinespring dilation of the corresponding channel \cite{stinespring1955,devetak2005,kretschmann2008}. Accordingly, $C(\rho_{AB})$ characterizes the remote coherence preparation capability of the accessible link \cite{hu2016b,chitambar2016}, $C(\rho_{A\bar{B}})$ quantifies the complementary share of this capability that is carried by the inaccessible part \cite{martinmartinez2011}, and $C(\rho_{B\bar{B}})$ characterizes the receiver-environment link. Thus, the scaled radial coordinate specifies where the receiving node is placed inside the noisy environment. The configuration is illustrated in Fig.~\ref{fig:1}. 

\begin{figure}
    \centering
    \includegraphics[width=0.99\linewidth]{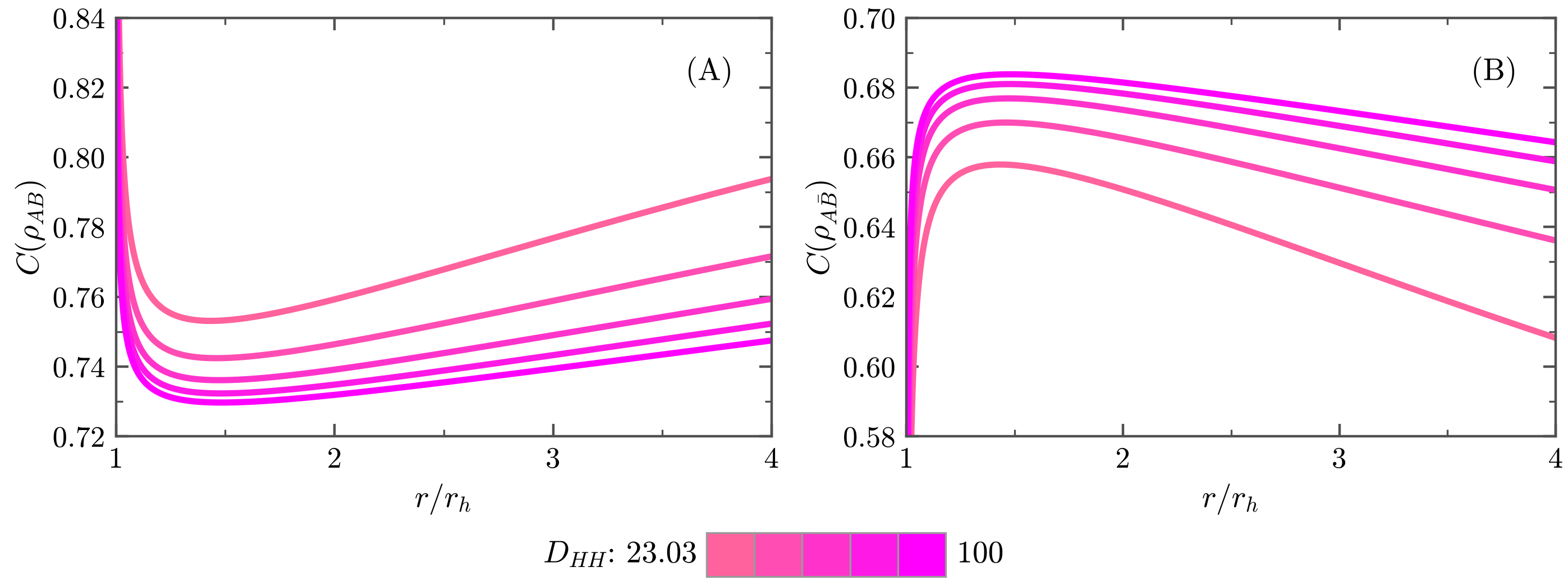}
    \caption{Maximal steered coherence as a function of the scaled radius $r/r_h$ for the (A): Alice-Bob ($\rho_{AB}$) and  (B): Alice-Anti-Bob ($\rho_{A\bar{B}}$) systems, respectively. Results are presented for selected values of constant $D_{HH}$  and $\omega=1$.}
    \label{fig:2}
\end{figure}

As a first step, we have analyzed the characteristics of MSC for the physically accessible system (link) of Alice and Bob from Eq.~\eqref{eq:19}. The corresponding plots of $C(\rho_{AB})$ have been displayed in panel (A) of Fig.~\ref{fig:2}. Notably, MSC approaches unity in the near-horizon limit ($r/r_h \sim 1$), as a consequence of the vanishing effective local temperature in the considered model. Here, horizon values refer to the limit $r\to r_h^{+}$ ($T_{HH}\to0^{+}$). As the scaled radius increases, MSC initially decreases sharply and subsequently recovers the behavior characteristic of quantum correlations known from the cases where the quantum atmosphere argument is absent. Hence, there exists a specific distance at which the remote preparation of coherence is most constrained. In other words, steering is harder to achieve at some radius away from the BH event horizon, rather than at the horizon itself.

\begin{figure}[h]
    \centering
    \includegraphics[width=0.99\linewidth]{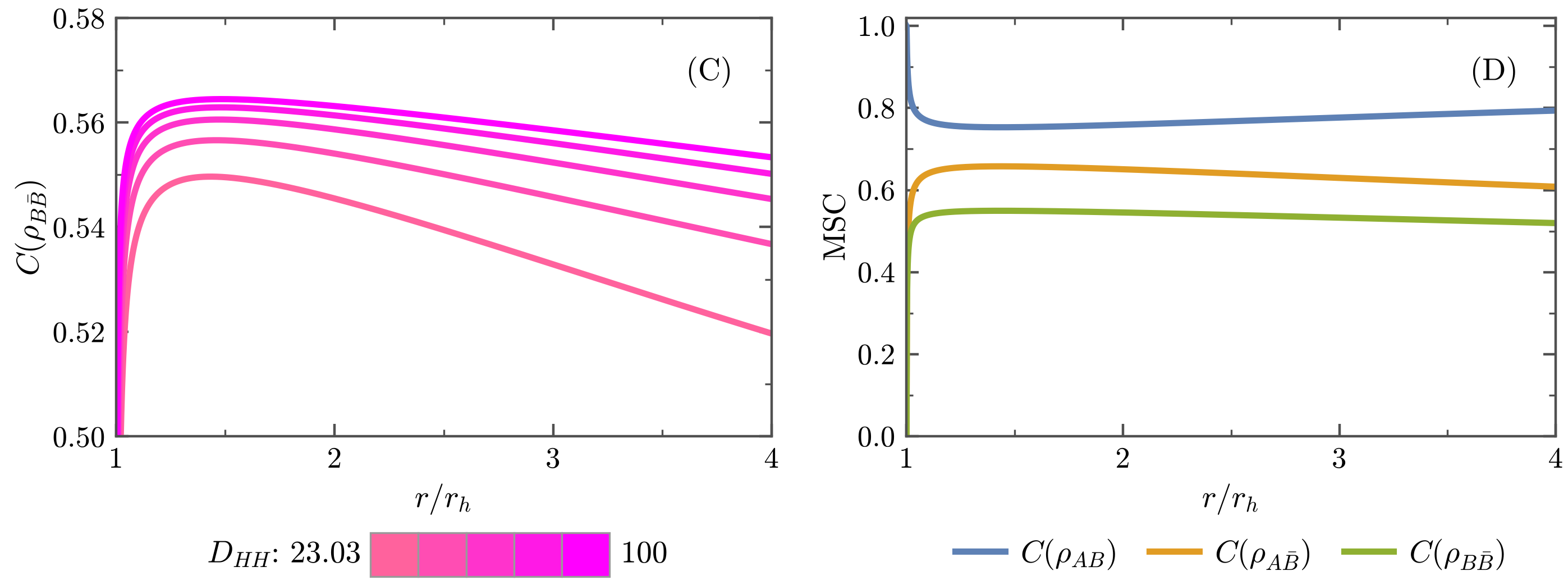}
    \caption{(C): Maximal steered coherence as a function of the scaled radius $r/r_h$ for the Bob$\rightarrow$Anti-Bob ($\rho_{B\bar{B}}$) system for selected values of $D_{HH}$  and $\omega=1$. (D): Comparison of the behavior of MSC as a function of the scaled radius $r/r_h$ for different systems and $D_{HH}=23.03$.}
    \label{fig:3}
\end{figure}

We note that, as with the coherence measures analyzed earlier \cite{kaczmarek2025}, the constant $D_{HH}$ affects MSC differently than it affects nonlocal correlations \cite{kaczmarek2023b}. Specifically, varying $D_{HH}$ modifies not only the amplitude, but also the position of the changes for the MSC. As such, different values of $D_{HH}$ lead to different spatial profiles of the local temperature, consequently modifying the radial dependence. Nevertheless, the qualitative behavior remains preserved. MSC exhibits its most pronounced modification in the region associated with the atmospheric peak, revealing radial signatures of the quantum atmosphere as anticipated above. In fact, this redistribution is exact. This comes from the fact that Eqs.~\eqref{eq:19} and~\eqref{eq:20} lead to $C^{2}(\rho_{AB})+C^{2}(\rho_{A\bar{B}})=1$ for any radius, frequency and
$D_{HH}$, so that a decrease of one quantity is always related to an increase in the other. Note that this is an exact complementarity relation between independently optimized quantities, and not a proof of conservation or transfer of a physical
resource.

As a next step, we have considered MSC for the Alice-Anti-Bob system, given by Eq.~\eqref{eq:20}. The corresponding plots of $C(\rho_{A\bar{B}})$ have been shown in panel (B) of Fig.~\ref{fig:2}. Unlike the Alice-Bob case, in which the atmosphere causes a reduction of the remotely accessible coherence, this system shows an opposite response. It comes from the complementary dependence of Eqs.~\eqref{eq:19} and~\eqref{eq:20} on the local temperature. Indeed, while $C(\rho_{AB})$ decreases with increasing temperature, $C(\rho_{A\bar{B}})$ increases with it.  Therefore, the spatial profile of the MSC gives, as expected, also a direct signature of the redistribution of the ability to prepare coherence remotely between accessible and inaccessible regions.

Then, we have considered MSC for the Bob-Anti-Bob system, given by Eq.~\eqref{eq:21}. The corresponding plots of $C(\rho_{B\bar{B}})$ have been depicted in panel (C) of Fig.~\ref{fig:3}. One can observe that, contrary to the Alice-Bob case, increasing the distance from the horizon leads to an initial increase of the MSC from zero at the horizon up to a maximum, followed by a slow decrease towards its asymptotic value. This behavior is qualitatively similar to that observed for the Alice-Anti-Bob system. Although the Bob-Anti-Bob MSC combines the contributions associated with both sides of the horizon and depends on the Bogoliubov coefficients through a more complex form, $C(\rho_{B\bar{B}})=\alpha\beta/\sqrt{1-\beta^4}$, it is, like $C(\rho_{A\bar{B}})$, an increasing function of the local temperature. Therefore, its maximum in the radial dependence is located in the region associated with the quantum atmosphere, indicating that signatures of this atmosphere are not restricted to the remote preparation of coherence involving an observer located asymptotically far from the BH, but can also be identified in the correlations between the modes associated with the exterior and interior regions of the considered BH. Furthermore, the dependence on $D_{HH}$ is also visible for this system. As with the other systems, changing this constant modifies the profile of the local temperature and therefore has an impact on the radial position and magnitude of the characteristic variation of the MSC. However, the qualitative behavior of these curves remains unchanged, suggesting that the observed behavior is not an artifact of the value of $D_{HH}$ within the considered range ($23.03\le D_{HH}\le100$). Note that a more detailed discussion of the nature of this constant is beyond the scope of our work. 

Finally, a comparison of MSC for the three considered systems is presented in panel (D) of Fig.~\ref{fig:3}. One can notice that these subsystems respond differently to the same radial variations of the local temperature. In particular, the Alice-Bob and Alice-Anti-Bob systems present complementary behavior, highlighting the expected redistribution of steerability between these two parts. On the other hand, the Bob-Anti-Bob system follows the trend of the Alice-Anti-Bob one, i.e. it increases with the local temperature, but it takes systematically smaller values ($C(\rho_{B\bar{B}})<C(\rho_{A\bar{B}})$) and varies less as the scaled distance changes, due to the simultaneous involvement of modes from both sides of the EH. Despite these differences, all three configurations display a characteristic change in their radial behavior in the region associated with the quantum atmosphere. This common feature indicates that the spatially extended origin of Hawking radiation leaves a detectable signature on these different steering configurations, and hence on the ability to prepare coherence remotely at a distant node. It is also worth noting that MSC for all considered configurations shows a behavior close to saturation, meaning that the characteristic changes induced by the quantum atmosphere are followed by a region in which the MSC varies only slightly with the radial position. Such behavior is consistent with the fact that, sufficiently far from the atmosphere, the local temperature tends towards its asymptotic value, i.e., the Hawking temperature \cite{kaczmarek2025}. As a consequence, the corresponding Bogoliubov coefficients approach their asymptotic form. Therefore, the influence of the characteristic spatial structure of the quantum atmosphere slowly vanishes, and the MSC recovers its behavior expected in the asymptotic region. Quantitatively, the saturation is approached asymptotically rather than reached at a finite radius: for $r\to\infty$ one has $T_{HH}\to T_H$, and the MSC tends to the values obtained previously in \cite{du2024}.

\section{Summary and conclusions}
\label{summary}

In this work, we have investigated how spacetime geometry shapes MSC as an operational resource for possible quantum communication, using the black hole quantum atmosphere hypothesis as a source of position-dependent noise. By modeling the local thermal environment through the Hartle-Hawking temperature $T_{HH}(r)$, we have computed fermionic MSC across three distinct bipartite configurations, i.e. the physically accessible Alice-Bob system, the inaccessible Alice-Anti-Bob system, and the Bob-Anti-Bob system involving modes from both sides of the event horizon. Specifically, it has been shown that MSC reveals the characteristic radial variation associated with the atmosphere for all considered configurations, consistently with previous studies \cite{kaczmarek2023b,kaczmarek2025,liu2026}. Thus, it indicates that remote coherence preparation is most constrained at a macroscopic distance in the region where the temperature reaches its peak. Far away from this region, MSC saturates towards its asymptotic Hawking value. Changing $D_{HH}$ modifies both the radial position and magnitude of this feature, in accordance with previous results for coherence measures \cite{kaczmarek2025,liu2026} and in contrast to nonlocal correlations \cite{kaczmarek2023b}. However, the qualitative behavior is independent of this constant. It has been further shown that Alice-Bob and Alice-Anti-Bob respond in an opposite manner to this geometry, in agreement with previous investigations \cite{kaczmarek2025,liu2026}. This redistribution follows a sum rule: $C^{2}(\rho_{AB})+C^{2}(\rho_{A\bar{B}})=1$ for any radius, frequency, and $D_{HH}$. Since $\rho_{{A}\bar{B}}$ is the output of the complementary channel, the steered coherence lost by the accessible link is mirrored by a gain in the inaccessible part. We stress that this is a complementarity between independently optimized quantities, not a strict conservation law. Finally, it has been noticed that Bob-Anti-Bob shows its extremum in the same region as Alice-Anti-Bob, similarly to the earlier studies \cite{liu2026}. Consequently, the atmospheric signature is also present in correlations between exterior and interior modes, not only in setups involving an asymptotic observer. Despite this common feature, the sense of the response depends on the bipartition: Alice-Bob decreases with the local temperature, whereas Alice-Anti-Bob and Bob-Anti-Bob increase with it, the latter with systematically smaller values, suggesting that the nature of the bipartition strongly influences its ability to serve as an operational resource. Overall, these findings show that Alice's ability to steer Bob's coherence is affected by the radiation profile related to the quantum atmosphere in a way that is vastly different from the standard approach of the BH radiation, where the correlations are affected in close proximity to the event horizon \cite{kaczmarek2023}. 

These results have implications for remote coherence preparation in relativistic settings. First, the fact that measurements on Alice's subsystem can shape the distribution of coherence in Bob's subsystem highlights the operational role of quantum steering in this preparation \cite{hu2016b,hu2016}. Second, the accessible MSC for the fermionic case never drops below $\frac{1}{\sqrt{2}}$, whatever the local temperature, which provides a guaranteed threshold for the resource. Third, the radial profile provides a placement guideline for the receiving node. Specifically, it should avoid the atmospheric peak region, and beyond it, the asymptotic saturation behavior makes the resource insensitive to the exact location. Fourth, since MSC requires no externally chosen coherence basis \cite{hu2016b}, it preserves its meaning when the notion of a local mode depends on the observer's trajectory \cite{alsing2006,hu2016b}. At the same time, MSC is a state-based quantifier, and a nonzero value does not by itself establish EPR steerability, the fidelity of a remote-state-preparation protocol, or deterministic preparation. Moreover, the quantities involving Anti-Bob cannot be exploited by exterior observers, since $\bar{B}$ lies behind the event horizon and no measurement outcome can be sent from it to Bob \cite{martinmartinez2011,hu2016,hu2018}. 

Further investigations should extend the present analysis to the study of specific quantum-communication protocols under relativistic and distance-dependent effects, such as the Unruh effect \cite{ahn2018,li2024}, thermal noise and decoherence \cite{rosati2018}, and transmission losses \cite{ulanov2015}. These include comparing MSC with the other remote-coherence quantifiers mentioned in the introduction (SIC \cite{hu2016}, COA \cite{zhao2021}, ADC \cite{chitambar2016}), evaluating operational quantities, such as the fidelity and success probability of remote state preparation \cite{yang2017,wang2008}, and applying the same node-placement framework at both terrestrial and interplanetary scales \cite{kohlrus2017,liu2020,sidhu2021,villoresi2008}.

\bibliographystyle{apsrev4-2}
\bibliography{bibliography}

\end{document}